\documentclass[11pt,a4paper]{article}
\usepackage[margin=25mm]{geometry}
\usepackage{amsmath,amssymb,booktabs,array,graphicx}
\usepackage[colorlinks=true,linkcolor=blue,citecolor=blue,urlcolor=blue]{hyperref}
\usepackage{cite}

\newcommand{\tr}{\mathrm{tr}}
\newcommand{\arxiv}[1]{\href{https://arxiv.org/abs/#1}{arXiv:#1}}
\allowdisplaybreaks

\begin{document}
\begin{titlepage}
\begin{flushright}
{\small
NITEP 291}
\end{flushright}
\begin{center}
{\Large\bf Georgi--Jarlskog Mass Matrices from\\[4pt] Non-Invertible Selection Rules}

\vspace{10mm}
{\large Naoyuki Haba$^{a,b}$, Junpei Ikemoto$^{a}$, Keisuke Nagano$^{a}$, Yasuhiro Shimizu$^{a,b}$,\\[3pt] Toshifumi Yamada$^{c}$ and Taiga Yoshimura$^{a}$}

\vspace{6mm}
{\it $^{a}$Department of Physics, Osaka Metropolitan University, Osaka 558-8585, Japan}\\
{\it $^{b}$Nambu Yoichiro Institute of Theoretical and Experimental Physics (NITEP),\\ Osaka Metropolitan University, Osaka 558-8585, Japan}\\
{\it $^{c}$Department of Mathematical Informatics, Meiji Gakuin University, Yokohama 244-8539, Japan}

\vspace{10mm}
{\bf Abstract}
\end{center}
We study the Georgi--Jarlskog (GJ) mass matrices in the $SU(5)$ grand unified theory with the Higgs fields $\mathbf 5_H$ and $\mathbf{45}_H$.
Since the fusion of the charges of an Abelian symmetry is unique, the up-type GJ texture cannot be realized by any Abelian symmetry unless additional Higgs fields are introduced.
We show that non-invertible selection rules $\mathbb Z_M/H$, whose labels are $H$-orbits of $\mathbb Z_M$ charges and fuse into sums of labels, realize the GJ textures exactly with a single $\mathbf 5_H$ and a single $\mathbf{45}_H$.
The smallest rules are $\mathbb Z_{31}/\langle5\rangle$ for the original texture and $\mathbb Z_{13}/\langle3\rangle$ for a variant with $(2,3)$ and $(3,2)$ entries in the down-type sector.
For the variant, the mixing of the Higgs doublets is obtained by assigning a label to the adjoint Higgs field $\mathbf{24}_H$, and in an example based on $\mathbb Z_{30}/\langle11,-1\rangle$, all dimension-five Yukawa operators are forbidden by an exact $\mathbb Z_2$ symmetry.
We also compare the tree-level textures with the running masses and mixing at the GUT scale, and find that the observed mass ratios exceed the GJ values by 25--60\% in the non-supersymmetric model. The texture zeros regenerated by loops change the quark masses and mixing by less than $5\%$ if the light Higgs doublet comes mostly from $\mathbf 5_H$, and the textures are stable.
\end{titlepage}

\section{Introduction}
The origin of the masses and mixing of quarks and leptons is one of the open questions of the Standard Model (SM). One approach is to assume that some entries of the fermion mass matrices vanish. Such texture zeros reduce the number of free parameters and lead to relations between mixing angles and mass ratios.
The approach originates from the empirical relation $\tan\theta_C\simeq\sqrt{m_d/m_s}$, noticed in 1968--1969~\cite{Gatto:1968ss,Cabibbo:1968vn,Oakes:1969vm}, which was derived in 1977 from the two-generation mass matrix~\cite{Weinberg:1977hb,Wilczek:1977uh,Fritzsch:1977za}
\begin{equation}
\begin{pmatrix}0&m_{12}\\ m_{12}&m_{22}\end{pmatrix},\qquad |m_{12}|\ll|m_{22}|,
\label{eq:weinberg}
\end{equation}
whose eigenvalues are $m_1\simeq m_{12}^2/m_{22}$ and $m_2\simeq m_{22}$. Here, the hierarchy $|m_{12}|\ll|m_{22}|$ is an input, while the vanishing $(1,1)$ entry predicts the mixing angle $\theta\simeq\sqrt{m_1/m_2}$.
However, such texture zeros have mostly been imposed as an ansatz. In this paper, we show that non-invertible selection rules make it possible to assign labels to the fields such that a given texture, including one that no Abelian symmetry can realize, follows from the selection rule.

Fritzsch extended Eq.~\eqref{eq:weinberg} to three generations with six texture zeros~\cite{Fritzsch:1978vd,Fritzsch:1979zq}, whose predictions are now excluded by $|V_{cb}|$ and $|V_{ub}/V_{cb}|$~\cite{Belfatto:2023qza}. Other representative textures include the nearest-neighbor-interaction form~\cite{Branco:1988iq}, the five-zero textures of Ramond, Roberts and Ross~\cite{Ramond:1993kv} and the two-zero textures of the neutrino mass matrix~\cite{Frampton:2002yf}. Reviews are found in Refs.~\cite{Fritzsch:1999ee,Xing:2019vks,Ludl:2015lta}.
In the minimal $SU(5)$ grand unified theory (GUT), the down-type quark and charged-lepton mass matrices are transposes of each other, which gives the relations $m_s=m_\mu$ and $m_d=m_e$ at the GUT scale in conflict with the data. Georgi and Jarlskog (GJ)~\cite{Georgi:1979df} introduced a Higgs field $\mathbf{45}_H$ that contributes only to the $(2,2)$ entry of the down-type mass matrix, which leads to
\begin{equation}
m_b=m_\tau,\qquad m_\mu=3m_s,\qquad m_e=\frac{m_d}{3}
\label{eq:GJrelation}
\end{equation}
at the GUT scale. Combined with an up-type texture of the Fritzsch form, this texture predicts $|V_{cb}|\simeq\sqrt{m_c/m_t}$ and $|V_{ub}|\simeq\sqrt{m_u/m_t}$~\cite{Harvey:1980je,Harvey:1981hk,Dimopoulos:1992prl,Dimopoulos:1992prd}, and a variant with $(2,3)$ and $(3,2)$ entries adjusts them~\cite{Ramond:1993kv,Roberts:2001zy}.

Texture zeros have been attributed to discrete flavor symmetries since the early works~\cite{Wilczek:1977uh}, and Abelian symmetries, such as the $U(1)$ of the Froggatt--Nielsen mechanism~\cite{Froggatt:1978nt}, as well as non-Abelian discrete symmetries~\cite{Ishimori:2010au}, have been widely used. For an Abelian symmetry, however, the product of two fields carries a unique charge. In Section~\ref{sec:nogo}, we show that the up-type GJ texture cannot be obtained with a single $\mathbf 5_H$. If the $(2,3)$ and $(3,3)$ entries are allowed, $\mathbf{10}_2$ and $\mathbf{10}_3$ must have the same charge. Then the $(2,2)$ entry is also allowed. An Abelian symmetry thus requires additional Higgs fields~\cite{Grimus:2004hf}.

Generalized global symmetries~\cite{Gaiotto:2014kfa} include non-invertible symmetries, whose fusion rules are not given by group multiplication~\cite{Schafer-Nameki:2023jdn,Shao:2023gho}. They lead to selection rules different from those of groups~\cite{Kaidi:2024wio}. Such rules arise in string compactifications~\cite{Kobayashi:2024yqq,Kobayashi:2025ocp} and have been applied to fermion textures~\cite{Kobayashi:2024tex,Kobayashi:2025knot,Kobayashi:2025lep,Jiang:2026qtz}, including those of the neutrino mass matrix~\cite{Jiang:2025msw,Qu:2026tzn,Kitagawa:2026ozt} and those in the $SO(10)$ GUT~\cite{Chen:2026utz}, the strong CP problem~\cite{Kobayashi:2025scp} and the Froggatt--Nielsen mechanism~\cite{Ding:2026fn}. In the simple class $\mathbb Z_M/H$, the labels are the orbits of $\mathbb Z_M$ charges under a subgroup $H$ of the group of units, the fusion of two labels is a sum of labels, and a coupling is allowed when the sum contains zero. This class contains the rules obtained from the $\mathbb Z_2$ and $\mathbb Z_3$ gaugings of $\mathbb Z_M$, and those from more general $\mathbb Z_n$ gaugings are discussed in Ref.~\cite{Qu:2026tzn}.

In this paper, we show that the rules $\mathbb Z_M/H$ realize the GJ textures in the $SU(5)$ GUT with a single $\mathbf 5_H$ and a single $\mathbf{45}_H$. Since the fusion is not unique, $\mathbf{10}_3\,\mathbf 5_H$ can couple to both $\mathbf{10}_2$ and $\mathbf{10}_3$, while $\mathbf{10}_2\,\mathbf 5_H$ does not couple to $\mathbf{10}_2$. We find that the smallest rules are $\mathbb Z_{31}/\langle5\rangle$ for the original texture and $\mathbb Z_{13}/\langle3\rangle$ for the variant.

This paper is organized as follows. In Section~\ref{sec:model}, we introduce the model and the selection rules. Section~\ref{sec:nogo} shows the no-go for Abelian symmetries, and Sections~\ref{sec:realization} and \ref{sec:higgs} present the label assignments and the Higgs sector. Section~\ref{sec:loop} estimates the radiative regeneration of the texture zeros, Section~\ref{sec:comparison} compares the textures with the data, and Section~\ref{sec:summary} summarizes the paper.

\section{Model and selection rule}\label{sec:model}

\subsection{Yukawa couplings and textures}\label{sec:yukawa}
We consider a non-supersymmetric $SU(5)$ GUT model that contains three generations of left-handed Weyl fermions $\mathbf{10}_i$ and $\bar{\mathbf 5}_i$ ($i=1,2,3$), the Higgs fields $\mathbf 5_H$ and $\mathbf{45}_H$, and the adjoint Higgs field $\mathbf{24}_H$ that breaks $SU(5)$. The renormalizable Yukawa couplings are of the following four types
\begin{equation}
\mathbf{10}_i\,\mathbf{10}_j\,\mathbf 5_H,\qquad
\mathbf{10}_i\,\mathbf{10}_j\,\mathbf{45}_H,\qquad
\mathbf{10}_i\,\bar{\mathbf 5}_j\,\mathbf 5_H^*,\qquad
\mathbf{10}_i\,\bar{\mathbf 5}_j\,\mathbf{45}_H^*,
\label{eq:yukawa}
\end{equation}
whose coupling matrices we denote by $Y_{5u}$, $Y_{45u}$, $Y_{5d}$ and $Y_{45d}$, respectively. The $SU(5)$ contractions make $Y_{5u}$ symmetric, $Y_{5u}^T=Y_{5u}$, and $Y_{45u}$ antisymmetric, $Y_{45u}^T=-Y_{45u}$.
Let $v_5$ and $v_{45}$ be the vacuum expectation values (VEVs) of the $SU(2)_L$ doublet components of $\mathbf 5_H$ and $\mathbf{45}_H$. After the normalization factors of the doublet components are absorbed into the coupling matrices, the up-type quark, down-type quark and charged-lepton mass matrices are given by
\begin{equation}
M_u=v_5\,Y_{5u}+v_{45}\,Y_{45u},\qquad
M_d=v_5^*\,Y_{5d}+v_{45}^*\,Y_{45d},\qquad
M_e^T=v_5^*\,Y_{5d}-3\,v_{45}^*\,Y_{45d},
\label{eq:decomp}
\end{equation}
where the rows of the mass matrices refer to the $SU(2)_L$ doublets, $Q_i\subset\mathbf{10}_i$ and $L_i\subset\bar{\mathbf 5}_i$, and $-3$ is the Clebsch--Gordan coefficient of $\mathbf{45}_H$.
Hence, $\mathbf 5_H$ gives the symmetric part of $M_u$ and $\mathbf{45}_H$ gives its antisymmetric part. Since the up-type texture considered below is symmetric, we require $Y_{45u}=0$. Namely, the three couplings $\mathbf{10}_i\,\mathbf{10}_j\,\mathbf{45}_H$ ($i<j$) must be forbidden. Then $\mathbf{45}_H$ contributes only to $M_d$ and $M_e$ through $Y_{45d}$.

The textures we consider are
\begin{equation}
M_u=\begin{pmatrix}0&a&0\\a&0&b\\0&b&c\end{pmatrix},\qquad
M_d=\begin{pmatrix}0&A&0\\A'&C&D\\0&D'&B\end{pmatrix},\qquad
M_e=\begin{pmatrix}0&A'&0\\A&-3C&D'\\0&D&B\end{pmatrix},
\label{eq:texture}
\end{equation}
where $C$ comes from $\mathbf{45}_H$ and all the other entries come from $\mathbf 5_H$. The original GJ texture~\cite{Georgi:1979df} has $D=D'=0$, and together with the up-type texture it forms the predictive framework of Refs.~\cite{Harvey:1980je,Harvey:1981hk,Dimopoulos:1992prl,Dimopoulos:1992prd}. The texture with $D,D'\neq0$ is a standard modification that adjusts $V_{cb}$ and $V_{ub}$~\cite{Ramond:1993kv,Roberts:2001zy}, and we call it the variant in what follows.

\subsection{Non-invertible selection rules}\label{sec:rule}
The selection rule $\mathbb Z_M/H$ is defined as follows. Each field $\phi$ carries a label $[\phi]$, which is an $H$-orbit of $\mathbb Z_M$,
\begin{equation}
\mathcal O_q=\{hq\bmod M\mid h\in H\},
\label{eq:orbit}
\end{equation}
where $H$ is a subgroup of the group of units of $\mathbb Z_M$. The conjugate field $\phi^*$ carries the orbit $\mathcal O_{-q}=-\mathcal O_q$, and a real field must carry a self-conjugate label, $\mathcal O_{-q}=\mathcal O_q$. The labels obey the fusion rule
\begin{equation}
\mathcal O_r\otimes\mathcal O_s=\sum_t N_{rs}^{\ t}\,\mathcal O_t,
\label{eq:fusion}
\end{equation}
where $N_{rs}^{\ t}$ is a non-negative integer, and it is non-zero if and only if $\mathcal O_t$ is contained in the sumset $\mathcal O_r+\mathcal O_s=\{x+y\bmod M\mid x\in\mathcal O_r,\ y\in\mathcal O_s\}$. For $H=\{1\}$, each orbit consists of a single charge, and Eq.~\eqref{eq:fusion} reduces to the unique fusion $\mathcal O_r\otimes\mathcal O_s=\mathcal O_{r+s}$ of the ordinary (Abelian) $\mathbb Z_M$ symmetry. For $H\neq\{1\}$, on the other hand, the fusion of two labels is in general a sum of several labels, and a label that consists of more than one charge has no inverse, because $\mathcal O_q\otimes\mathcal O_{-q}$ contains $\mathcal O_0$ together with other labels. This is why the rule is called non-invertible.

A coupling is allowed if and only if the fusion of the labels of its fields contains the trivial label $\mathcal O_0$. For the three-point Yukawa couplings in Eq.~\eqref{eq:yukawa}, for example, the coupling $\mathbf{10}_i\,\mathbf{10}_j\,\mathbf 5_H$ is allowed if and only if
\begin{equation}
[\mathbf{10}_i]\otimes[\mathbf{10}_j]\otimes[\mathbf 5_H]\ni\mathcal O_0,
\label{eq:rule}
\end{equation}
and the same holds for the other couplings with $-[\phi]$ for a conjugate field $\phi^*$. Equivalently, one can choose one representative from each orbit such that their sum vanishes modulo $M$. Since sumsets of orbits are $H$-invariant, tree-level compositions of allowed vertices are also allowed, while loop diagrams violate the rule~\cite{Kaidi:2024wio}.
The rule $\mathbb Z_M/H$ is the selection rule of fields labeled by the conjugacy classes of the finite group $G=\mathbb Z_M\rtimes H$, where $h\in H$ acts on $\mathbb Z_M$ by multiplication. Since the conjugation of $x\in\mathbb Z_M$ by $(y,h)\in G$ gives $hx$, the conjugacy classes of $G$ contained in $\mathbb Z_M$ are the $H$-orbits, and the coefficients $N_{rs}^{\ t}$ in Eq.~\eqref{eq:fusion} are the class multiplication coefficients~\cite{Kaidi:2024wio,Dong:2025jra}.

\section{No-go for Abelian symmetries}\label{sec:nogo}
For an ordinary (Abelian) symmetry, such as $U(1)$, $\mathbb Z_N$ or a product of them, the fusion is unique: the charges of fields simply add up, the product of two fields carries a single charge, and every charge has a unique inverse. Let $q_i$ and $q_H$ be the charges of $\mathbf{10}_i$ and $\mathbf 5_H$. The Yukawa coupling $\mathbf{10}_i\,\mathbf{10}_j\,\mathbf 5_H$ is allowed if and only if $q_i+q_j+q_H=0$, so that, for given $\mathbf{10}_j$ and $\mathbf 5_H$, only a field with the single charge $-(q_j+q_H)$ can complete the coupling. The $(3,3)$ and $(2,3)$ entries of $M_u$ require $2q_3+q_H=0$ and $q_2+q_3+q_H=0$. Namely, both $\mathbf{10}_3$ and $\mathbf{10}_2$ must cancel the single charge $q_3+q_H$ of $\mathbf{10}_3\,\mathbf 5_H$. Hence, we obtain $q_2=q_3$ and $2q_2+q_H=0$, and the $(2,2)$ entry is also allowed. Therefore, $M_u$ in Eq.~\eqref{eq:texture} cannot be realized by any Abelian symmetry with the field content of Section~\ref{sec:model}, which contains a single $\mathbf 5_H$. By extending the above reasoning, one also finds that the down-type texture of the variant cannot be realized by any Abelian symmetry with a single $\mathbf 5_H$: if the $(2,3)$, $(3,2)$ and $(3,3)$ entries of $Y_{5d}$ are allowed, the $(2,2)$ entry is also allowed, and the Clebsch--Gordan factor $-3$ is lost.

With renormalizable Yukawa couplings and the fermions of Section~\ref{sec:model}, an Abelian symmetry can reproduce the GJ texture only if Higgs fields with different charges are added. In general, texture zeros in arbitrary entries can be enforced by Abelian symmetries with a sufficient number of scalar fields~\cite{Grimus:2004hf}. For example, suppose that there is a second Higgs field $\mathbf 5_H'$ with charge $q_H'=-(q_2+q_3)$, and that $q_H=-2q_3$ and $q_1=2q_3-q_2$. Then the $(1,2)$ and $(3,3)$ entries of $M_u$ come from $\mathbf 5_H$ and the $(2,3)$ entry comes from $\mathbf 5_H'$, while all the zeros of $M_u$ are forbidden for $q_2\neq q_3$ (for $\mathbb Z_N$, with $N\ge4$ and $q_3-q_2=1$). The light Higgs doublet must then be a mixture of the doublets of $\mathbf 5_H$, $\mathbf 5_H'$ and $\mathbf{45}_H$.

The non-invertible rules evade this no-go because the fusion in Eq.~\eqref{eq:fusion} is not unique. Then $\mathbf{10}_3\,\mathbf 5_H$ can couple to both $\mathbf{10}_2$ and $\mathbf{10}_3$, while $\mathbf{10}_2\,\mathbf 5_H$ does not couple to $\mathbf{10}_2$. Therefore, the GJ textures can be realized with a single $\mathbf 5_H$ and a single $\mathbf{45}_H$, as shown in Section~\ref{sec:realization}.

\section{Realization by non-invertible selection rules}\label{sec:realization}
In this section, we present label assignments that realize the original and variant GJ textures.
We have scanned all $M\le40$ and all subgroups $H$ generated by at most two elements and, for each rule $\mathbb Z_M/H$, all assignments of labels to $\mathbf{10}_{1,2,3}$, $\bar{\mathbf 5}_{1,2,3}$, $\mathbf 5_H$ and $\mathbf{45}_H$. We have required that the allowed entries of the four types of Yukawa couplings in Eq.~\eqref{eq:yukawa} coincide with Eq.~\eqref{eq:texture} and $Y_{45u}=0$. We have checked the obtained assignments by listing all the allowed couplings. Examples, including the smallest solutions, are given in Table~\ref{tab:labels}.

\begin{table}[h]
\centering\small
\resizebox{\textwidth}{!}{\begin{tabular}{lcccc}
\toprule
rule & $\mathbf{10}_1,\mathbf{10}_2,\mathbf{10}_3$ & $\bar{\mathbf 5}_1,\bar{\mathbf 5}_2,\bar{\mathbf 5}_3$ & $\mathbf 5_H$ & $\mathbf{45}_H$\\
\midrule
\multicolumn{5}{l}{\emph{original GJ texture} ($D=D'=0$)}\\
$\mathbb Z_{31}/\langle5\rangle$ & $\{1,5,25\},\{11,24,27\},\{2,10,19\}$ & $\{6,26,30\},\{1,5,25\},\{0\}$ & $\{2,10,19\}$ & $\{12,21,29\}$\\
$\mathbb Z_{33}/\langle10,-1\rangle$ & $\{3,30\},\{4,7,26,29\},\{5,16,17,28\}$ & $\{8,14,19,25\},\{2,13,20,31\},\{15,18\}$ & $\{1,10,23,32\}$ & $\{6,27\}$\\
\midrule
\multicolumn{5}{l}{\emph{variant} ($D,D'\neq0$)}\\
$\mathbb Z_{13}/\langle3\rangle$ & $\{0\},\{1,3,9\},\{7,8,11\}$ & $\{7,8,11\},\{4,10,12\},\{1,3,9\}$ & $\{4,10,12\}$ & $\{0\}$\\
$\mathbb Z_{15}/\langle4,-1\rangle$ & $\{0\},\{1,4,11,14\},\{2,7,8,13\}$ & $\{5,10\},\{1,4,11,14\},\{3,12\}$ & $\{1,4,11,14\}$ & $\{0\}$\\
$\mathbb Z_{30}/\langle11,-1\rangle$ & $\{0\},\{2,8,22,28\},\{4,14,16,26\}$ & $\{10,20\},\{2,8,22,28\},\{6,24\}$ & $\{2,8,22,28\}$ & $\{0\}$\\
\bottomrule
\end{tabular}}
\caption{Examples of label assignments that realize the textures in Eq.~\eqref{eq:texture}. The rules with $-1\in H$ have only self-conjugate labels.}
\label{tab:labels}
\end{table}

For the original GJ texture, the smallest rule is $\mathbb Z_{31}/\langle5\rangle$ with $H=\{1,5,25\}$, whose labels are not self-conjugate, and the smallest rule with self-conjugate labels is $\mathbb Z_{33}/\langle10,-1\rangle$. Further solutions exist for $M=35$, $37$ and $39$, and there is none for $M\le30$.
On the other hand, the variant is already realized by $\mathbb Z_{13}/\langle3\rangle$.
In all cases, one $\mathbf{45}_H$ is sufficient for the Yukawa textures and no singlet field is needed. There is no solution with $H=\{1\}$, which is consistent with Section~\ref{sec:nogo}.
The groups $G=\mathbb Z_M\rtimes H$ for the rules in Table~\ref{tab:labels} are $\mathbb Z_{31}\rtimes\mathbb Z_3$, $D_3\times D_{11}$, $\mathbb Z_{13}\rtimes\mathbb Z_3=T_{13}$, $D_3\times D_5$ and $\mathbb Z_2\times D_3\times D_5$, where $D_n$ is the dihedral group of order $2n$. In the rules with $H\simeq\mathbb Z_2\times\mathbb Z_2$, the elements of $H$ act on $\mathbb Z_{15}\simeq\mathbb Z_3\times\mathbb Z_5$ and $\mathbb Z_{33}\simeq\mathbb Z_3\times\mathbb Z_{11}$ as independent signs, so that the rules factorize as $(\mathbb Z_3/\mathbb Z_2)\times(\mathbb Z_5/\mathbb Z_2)$ and $(\mathbb Z_3/\mathbb Z_2)\times(\mathbb Z_{11}/\mathbb Z_2)$, where $\mathbb Z_N/\mathbb Z_2$ identifies $x$ and $-x$. The up-type texture is fixed by the second factor, while the first factor is needed in the down-type sector. The two signs must be independent. No subgroup of order two, $H=\{1,h\}$ with $h^2\equiv1$, realizes either texture for $M\le40$ (76 subgroups). Hence, the $\mathbb Z_M/\mathbb Z_2$ rules of Ref.~\cite{Kobayashi:2024tex}, which have a single sign flip, are not sufficient.
As an illustration, for $\mathbb Z_{30}/\langle11,-1\rangle$, the entry $\mathbf{10}_1\,\mathbf{10}_2\,\mathbf 5_H$ is allowed by $0+2+28\equiv0$ and $\mathbf{10}_3\,\mathbf{10}_3\,\mathbf 5_H$ by $4+4+22\equiv0 \pmod{30}$, while the sumset for $\mathbf{10}_2\,\mathbf{10}_2\,\mathbf 5_H$ is $\{2,4,6,8,12,14,16,18,22,24,26,28\}$ and does not contain $0$.

\section{Higgs sector}\label{sec:higgs}
In this section, we construct the Higgs sector in which the light Higgs doublet is a mixture of the doublets of $\mathbf 5_H$ and $\mathbf{45}_H$, and examine the constraints that the selection rule imposes on it. We denote the components of $\mathbf 5_H$, $\mathbf{45}_H$ and $\mathbf{24}_H$ by $\mathcal H^a$, $\Phi^{ab}_{\ \ c}$ and $\Sigma^a_{\ b}$ ($a,b,c=1,\dots,5$), respectively, where $\Phi^{ab}_{\ \ c}=-\Phi^{ba}_{\ \ c}$ and $\sum_{b=1}^5\Phi^{ab}_{\ \ b}=0$.

\subsection{Mixing of the doublets}\label{sec:mixing}
The light Higgs doublet must be a mixture of the doublets of $\mathbf 5_H$ and $\mathbf{45}_H$, because the up-type masses come only from $\mathbf 5_H$ for $Y_{45u}=0$, while the entry $C$ of $M_d$ and $M_e$ comes only from $\mathbf{45}_H$.
We denote the mixing angle by $\alpha$, such that $|v_5|=v\cos\alpha$ and $|v_{45}|=v\sin\alpha$, where $v$ is the VEV of the light Higgs doublet.
The components of $\mathbf 5_H$ and $\mathbf{45}_H$ mix only after the $SU(5)$ breaking, and hence the mixing terms must contain $\mathbf{24}_H$. At the renormalizable level, the mixing terms are given by
\begin{equation}
T_1=\mathcal H^*_a\,\Sigma^c_{\ b}\,\Phi^{ab}_{\ \ c},\qquad T_2=\mathcal H^*_a\,\Sigma^c_{\ d}\,\Sigma^d_{\ b}\,\Phi^{ab}_{\ \ c},\qquad T_2'=\mathcal H^*_e\,\Sigma^e_{\ a}\,\Sigma^c_{\ b}\,\Phi^{ab}_{\ \ c}.
\label{eq:Tn}
\end{equation}
For $\langle\Sigma\rangle=\sigma\,{\rm diag}(2,2,2,-3,-3)$, the tracelessness of $\Phi$ gives
\begin{equation}
T_1\to5\sigma\,\mathcal H^*_aX^a,\qquad T_2\to-5\sigma^2\,\mathcal H^*_aX^a,\qquad T_2'\to5\sigma^2\Big(2\sum_{a=1}^{3}-3\sum_{a=4}^{5}\Big)\mathcal H^*_aX^a,
\label{eq:mixing}
\end{equation}
where $X^a=\sum_{b=1}^3\Phi^{ab}_{\ \ b}$ contains the doublet ($a=4,5$) and a triplet ($a=1,2,3$) of $\mathbf{45}_H$. All three terms thus mix the doublets of $\mathbf 5_H$ and $\mathbf{45}_H$. Since $T_2$ and $T_2'$ consist of the same fields, the selection rule allows or forbids them together.

\subsection{Constraint on the label of $\mathbf{24}_H$}\label{sec:label24}
Since $\mathbf{24}_H$ does not enter the renormalizable Yukawa couplings, its label can be chosen such that $T_1$ or $T_2$ (and hence $T_2'$) is allowed. The label must be self-conjugate because $\mathbf{24}_H$ is real.
Such a label, however, also allows higher-dimensional Yukawa operators with $\mathbf{24}_H$, which can fill the texture zeros. In fact, if $T_n$ is allowed, then, for every entry allowed for $\mathbf{10}\,\bar{\mathbf 5}\,\mathbf{45}_H^*$, the operator $\mathbf{10}\,\bar{\mathbf 5}\,\mathbf 5_H^*\,\mathbf{24}_H^n$ is also allowed. This is because sumsets of orbits are $H$-invariant: once the sumset of $T_n$ contains zero, the sumset of $\mathbf 5_H^*\,\mathbf{24}_H^n$ contains that of $\mathbf{45}_H^*$, and hence the sumset of $\mathbf{10}_i\,\bar{\mathbf 5}_j\,\mathbf 5_H^*\,\mathbf{24}_H^n$ contains that of $\mathbf{10}_i\,\bar{\mathbf 5}_j\,\mathbf{45}_H^*$.
In both textures, since the $(2,2)$ entry is allowed for $\mathbf{10}\,\bar{\mathbf 5}\,\mathbf{45}_H^*$, the operator $\mathbf{10}_2\,\bar{\mathbf 5}_2\,\mathbf 5_H^*\,\mathbf{24}_H^n$ is also allowed to fill the $(2,2)$ zero of $Y_{5d}$. For $n=1$, this contribution is of order $\langle\mathbf{24}_H\rangle/M_*\sim10^{-2}$ times a coefficient, where $M_*$ denotes the cutoff scale of the higher-dimensional operators. In such estimates, $\langle\mathbf{24}_H\rangle$ denotes the scale $\sigma$ of the VEV, and the numerical factors of ${\rm diag}(2,2,2,-3,-3)$ are included in the coefficient. Since $C\simeq y_s\sim10^{-4}$, the Clebsch--Gordan factor $-3$ in Eq.~\eqref{eq:texture} is lost unless the coefficient of the $\mathbf{10}_2\,\bar{\mathbf 5}_2\,\mathbf 5_H^*\,\mathbf{24}_H$ operator is unnaturally fine-tuned to be much smaller than $10^{-2}$. The label of $\mathbf{24}_H$ should therefore forbid all dimension-five Yukawa operators, so that the mixing arises solely from $T_2$ and $T_2'$.

We have included the label of $\mathbf{24}_H$ in the scan. For the original GJ texture, there exist assignments that allow the mixing, but in all of them, dimension-five Yukawa operators with one $\mathbf{24}_H$ fill some of the texture zeros. For the variant, there are assignments in which no dimension-five operator fills a zero. For $M\le40$, such assignments are found for $M=30$ and $M=40$. In these assignments, the mixing always comes from the quartic terms $T_2$ and $T_2'$.

\subsection{An example based on $\mathbb Z_{30}/\langle11,-1\rangle$}\label{sec:example}
An example is the last line of Table~\ref{tab:labels}, in which $\mathbf{24}_H$ carries the label $\mathcal O_1=\{1,11,19,29\}$. For this assignment, the renormalizable Yukawa couplings coincide with the variant texture, and all the Yukawa operators with one $\mathbf{24}_H$ are forbidden.
This is due to a parity of the labels. All the elements of $\mathcal O_1$ are odd, while those of all the other labels are even. Since $M$ is even and all the elements of $H$ are odd, the parity is preserved both by the identification and by the sum. Therefore, $\mathbf{24}_H\to-\mathbf{24}_H$ is an exact (invertible) $\mathbb Z_2$ symmetry. To be precise, $\mathbb Z_{30}/\langle11,-1\rangle\simeq\mathbb Z_2\times(\mathbb Z_{15}/\langle4,-1\rangle)$ holds, which can be checked by considering a bijective map $x\mapsto(x\bmod2,\ 8x\bmod15)$, and the $\mathbb Z_2$ gives the parity of the labels. Under this map, the labels of the fermions and of $\mathbf 5_H$ and $\mathbf{45}_H$ become $(0,\mathcal O)$, where $\mathcal O$ is the corresponding label in the $\mathbb Z_{15}/\langle4,-1\rangle$ line of Table~\ref{tab:labels}, and the label of $\mathbf{24}_H$ becomes $(1,\{2,7,8,13\})$. Unlike the non-invertible part of the rule, this $\mathbb Z_2$ symmetry is not violated by loops. It forbids all terms with an odd number of $\mathbf{24}_H$, such as the dimension-five Yukawa operators, $\tr\,\Sigma^3$, $\mathcal H^\dagger\Sigma\mathcal H$ and $T_1$. As a result, the doublets mix only through $T_2$ and $T_2'$. Since $\langle\Sigma\rangle$ breaks the $\mathbb Z_2$ symmetry spontaneously, domain walls are formed at the $SU(5)$ breaking transition. As in the case of monopoles, we assume that inflation occurs after the transition.

The absence of $\tr\,\Sigma^3$ does not prevent the breaking of $SU(5)$ to the SM gauge group. The potential of $\mathbf{24}_H$ is given by
\begin{equation}
V(\Sigma)=-\frac{m^2}{2}\tr\,\Sigma^2+\frac{\lambda_1}{4}\big(\tr\,\Sigma^2\big)^2+\frac{\lambda_2}{4}\tr\,\Sigma^4,
\end{equation}
and, at fixed $\tr\,\Sigma^2=1$, the direction of the VEV is determined by $\tr\,\Sigma^4$, which equals $7/30$ for the direction $(2,2,2,-3,-3)$ and $13/20$ for $(1,1,1,1,-4)$. Therefore, $SU(5)$ is broken to the SM gauge group for $\lambda_2>0$.
Similarly, the doublet-triplet splitting cannot come from $\mathcal H^\dagger\Sigma\mathcal H$, but it can be arranged with $\mathcal H^\dagger\Sigma^2\mathcal H\to\sigma^2(4|\mathcal H_T|^2+9|\mathcal H_D|^2)$, which gives different masses to the triplet $\mathcal H_T$ and the doublet $\mathcal H_D$. A light doublet then requires the same fine-tuning as in the minimal $SU(5)$ model.

The $\mathbb Z_2$ symmetry does not forbid operators with an even number of $\mathbf{24}_H$, and dimension-six Yukawa operators with two $\mathbf{24}_H$ fill the texture zeros. For example, the sumset of the labels of $\mathbf{10}_2\,\mathbf{10}_2\,\mathbf 5_H\,\mathbf{24}_H^2$ contains $0$. Therefore, the $(2,2)$ entry of $M_u$, which is forbidden at the renormalizable level, is filled at dimension six. In the same way, $\mathbf{10}_i\,\mathbf{10}_j\,\mathbf 5_H\,\mathbf{24}_H^2$ and $\mathbf{10}_i\,\bar{\mathbf 5}_j\,\mathbf 5_H^*\,\mathbf{24}_H^2$ are allowed for all $(i,j)$, and all the zeros of $M_u$, $M_d$ and $M_e$ are filled. The size of these operators is $(\langle\mathbf{24}_H\rangle/M_*)^2\simeq7\times10^{-5}$ for $\langle\mathbf{24}_H\rangle=2\times10^{16}$~GeV and $M_*=2.4\times10^{18}$~GeV, times a coefficient that must be smaller than about $0.04$ in order not to exceed the up-quark Yukawa coupling, $y_u\simeq3\times10^{-6}$.

\section{Radiative regeneration of the texture zeros}\label{sec:loop}
The selection rule holds at tree level and is violated by loops. Hence, the texture zeros are regenerated through the renormalization group (RG) evolution below the scale $\Lambda$ at which the rule holds.
In this section, we estimate the size of the regenerated entries and their effect on the predictions of the GJ textures.

\subsection{One-loop $\beta$ functions}\label{sec:beta}
We have implemented the fields $\mathbf{10}_i$, $\bar{\mathbf 5}_i$, $\mathbf 5_H$ and $\mathbf{45}_H$ in the general one-loop $\beta$ functions of Yukawa couplings~\cite{Machacek:1983fi,Luo:2002ti}. The RG equations read
\begin{equation}
16\pi^2\frac{dY}{d\ln\mu}=\beta_Y,\qquad Y=Y_{5u},\,Y_{45u},\,Y_{5d},\,Y_{45d}.
\label{eq:rge}
\end{equation}
The numbers of independent entries of $Y_{5u}$, $Y_{45u}$, $Y_{5d}$ and $Y_{45d}$ are $6$, $3$, $9$ and $9$, respectively, and we project the $\beta$ functions onto all the $27$ independent Yukawa structures, including those forbidden by the selection rule.
The gauge contribution, $-3g_5^2\{C_2(F),Y\}$ with $C_2(\mathbf{10})=18/5$ and $C_2(\bar{\mathbf 5})=12/5$, gives
\begin{align}
\beta_{5u}\big|_{\rm gauge}&=-\frac{108}{5}\,g_5^2\,Y_{5u}, &
\beta_{45u}\big|_{\rm gauge}&=-\frac{108}{5}\,g_5^2\,Y_{45u},\label{eq:gauge1}\\
\beta_{5d}\big|_{\rm gauge}&=-18\,g_5^2\,Y_{5d}, &
\beta_{45d}\big|_{\rm gauge}&=-18\,g_5^2\,Y_{45d},\label{eq:gauge2}
\end{align}
where $g_5$ is the $SU(5)$ gauge coupling. These terms are proportional to the corresponding Yukawa matrices and hence do not regenerate texture zeros, so we omit them below.

The texture zeros are regenerated by the terms cubic in the Yukawa couplings. For example, the up-type texture gives
\begin{align}
\big(Y_{5u}Y_{5u}^\dagger Y_{5u}\big)_{11}&=0,\\
\big(Y_{5u}Y_{5u}^\dagger Y_{5u}\big)_{13}&=(Y_{5u})_{12}\,(Y_{5u})_{23}^*\,(Y_{5u})_{33},\\
\big(Y_{5u}Y_{5u}^\dagger Y_{5u}\big)_{22}&=(Y_{5u})_{23}^2\,(Y_{5u})_{33}^*,
\end{align}
and the hierarchy of the Yukawa couplings implies
\begin{equation}
\frac{\big|\big(Y_{5u}Y_{5u}^\dagger Y_{5u}\big)_{13}\big|}{\big|\big(Y_{5u}Y_{5u}^\dagger Y_{5u}\big)_{22}\big|}
=\left|\frac{(Y_{5u})_{12}}{(Y_{5u})_{23}}\right|=\left|\frac ab\right|\ll1.
\end{equation}
Hence, among the up-type zeros, the $(2,2)$ entry is regenerated most strongly, by an amount proportional to $b^2c\simeq y_cy_t^2$.

\subsection{Size of the regenerated entries}\label{sec:size}
In the leading-logarithmic approximation, the regenerated entries are given by
\begin{equation}
Y(M_{\rm GUT})\simeq Y(\Lambda)-\frac{\beta_Y(\Lambda)}{16\pi^2}\ln\frac{\Lambda}{M_{\rm GUT}},
\label{eq:LL}
\end{equation}
where $\Lambda$ is the scale at which the selection rule is exact.
We identify $\Lambda$ with the cutoff scale $M_*$ of the higher-dimensional operators (Section~\ref{sec:label24}), and evolve the Yukawa couplings from $\Lambda=M_*=2.4\times10^{18}$~GeV down to $M_{\rm GUT}\simeq\langle\mathbf{24}_H\rangle=2\times10^{16}$~GeV, which gives $\ln(\Lambda/M_{\rm GUT})\simeq4.8$.
The 27 structures are normalized as in Eq.~(\ref{eq:decomp}), and their coefficients are fixed as in Section~\ref{sec:numerical} by the SM Yukawa couplings at $10^{16}$~GeV of Ref.~\cite{Antusch:2025hin}: $|a|$, $|b|$ and $|c|$ are determined by the three up-type couplings, and we set $|A|=|A'|=\sqrt{y_dy_s}$, $C=y_s-y_d$ and $B=y_b$, with the phase of $A$ fitted to $|V_{us}|$.
These values are the entries of Eq.~\eqref{eq:texture} in units of $v$, namely, the Yukawa couplings of the light Higgs doublet. By Eq.~\eqref{eq:decomp}, $Y_{5u}$ and $Y_{5d}$ are larger than them by $1/\cos\alpha$, and $Y_{45d}$ by $1/\sin\alpha$. Since the regenerated entries are cubic in the Yukawa couplings and are dominated by the terms with at least two factors of $Y_{5u}$, their ratios to the tree-level entries are proportional to $1/\cos^2\alpha$. Below, we show the results for $\cos\alpha\simeq1$. For other values, they should be multiplied by $1/\cos^2\alpha$.

For the original texture, the largest regenerated zero is the $(2,2)$ entry of $Y_{5u}$, $2.6\times10^{-5}$, which changes the charm Yukawa coupling by $1.8\%$, the largest change among the up-type Yukawa eigenvalues. The largest regenerated zero in the down-type sector is the $(2,3)$ entry of $Y_{5d}$, $9.3\times10^{-6}$, and the regenerated zeros shift $|V_{cb}|$ and $|V_{ub}|$ by $2.7\%$ and $4.4\%$, respectively. For the variant with $D=D'\simeq0.009B$, which reproduces $|V_{cb}|$ but not $|V_{ub}|$, the up-type sector is the same, and the regenerated zeros change the down-type Yukawa eigenvalues by $6.5\times10^{-4}$.

The down-type sector of the variant is more sensitive when $|V_{ub}|$ is also fitted, because this requires $0.4\lesssim|D'/B|\lesssim1.3$ (Section~\ref{sec:ckm}). The mixing of $\mathbf{10}_2$ and $\mathbf{10}_3$ through $(Y_{5u}^\dagger Y_{5u})_{23}\simeq b^*c$ then combines with $D'$ to regenerate the $(2,2)$ entry of $Y_{5d}$. At the fit points in this range, its size is $(3.6$--$7.4)\times10^{-6}$, and the regenerated zeros change the down-type Yukawa eigenvalues by at most about $3.5\%$ and the CKM matrix elements by less than $5\%$, while the up-type sector is the same as above. The change of the charged-lepton Yukawa eigenvalues depends on $m_\mu/m_s$, which is not fixed by the quark data (Section~\ref{sec:ckm}): it is below $1\%$ at the fit points with $m_\mu/m_s\gtrsim2.5$, but it reaches about $7\%$ at those with $m_\mu/m_s<1$.

Although the texture zeros are regenerated through the RG evolution, their effects on the quark masses and mixing remain at the level of a few percent for $\cos\alpha\simeq1$. Thus, the GJ textures are stable against the radiative violation of the selection rule. These corrections are too small to explain the discrepancies discussed in Section~\ref{sec:comparison}.

\section{Comparison with the observed masses and mixing}\label{sec:comparison}
In this section, we derive the mass relations of the textures in Eq.~\eqref{eq:texture} and their quark mixing, and compare them with the observed values evolved to the GUT scale. The mass matrices are diagonalized as $U_{fL}^\dagger M_fU_{fR}={\rm diag}(m_1,m_2,m_3)$ ($f=u,d,e$), and the CKM matrix is given by $V_{\rm CKM}=U_{uL}^\dagger U_{dL}$.

\subsection{Mass relations}\label{sec:massrel}
Since $M_e=M_d^T|_{C\to-3C}$, the determinants and the traces of $M_fM_f^\dagger$ give, for both textures,
\begin{equation}
m_em_\mu m_\tau=m_dm_sm_b,\qquad
\sum_{\ell=e,\mu,\tau}m_\ell^2-\sum_{q=d,s,b}m_q^2=8|C|^2.
\label{eq:massrel}
\end{equation}
For the original texture ($D=D'=0$), the third generation decouples, so that $m_\tau=m_b$ and $m_em_\mu=m_dm_s$ hold exactly, and the trace relation with $|C|\le m_s-m_d$ bounds $m_\mu/m_s$ from above, the bound being reached for $|A|=|A'|$. For $|A|=|A'|$, the trace relation becomes $m_\mu-m_e=3(m_s-m_d)$, and the GJ relations $m_\tau=m_b$, $m_em_\mu=m_dm_s$ and $m_\mu-m_e=3(m_s-m_d)$~\cite{Georgi:1979df,Naculich:1993ah} are recovered. Eq.~\eqref{eq:massrel} generalizes them to $|A|\neq|A'|$ and to the variant.
To leading order in the hierarchy $|c|,|B|,|D'|\gg|b|,|C|,|D|\gg|A|,|A'|\gg|a|$, we obtain
\begin{equation}
m_\tau\simeq m_b,\qquad
\frac{m_\mu}{m_s}\simeq\frac{|3+\kappa|}{|1-\kappa|},\qquad
\kappa\equiv\frac{DD'}{CB},
\label{eq:kappa}
\end{equation}
which reduces to the GJ relations in Eq.~\eqref{eq:GJrelation} for $\kappa=0$. In the variant, $m_\tau/m_b-1$ is of order $|C|^2/m_b^2$, and it is at most about $1\%$ at the fit points of Section~\ref{sec:ckm}. Therefore, $m_\tau\simeq m_b$ remains.

\subsection{Quark mixing}\label{sec:ckm}
In the same hierarchy, the left-handed rotations are given by small angles, and for the original texture we obtain
\begin{equation}
V_{us}\simeq\frac AC+\frac{ac}{b^2},\qquad
|V_{cb}|\simeq\left|\frac bc\right|\simeq\sqrt{\frac{m_c}{m_t}},\qquad
|V_{ub}|\simeq\left|\frac ab\right|\simeq\sqrt{\frac{m_u}{m_t}}.
\label{eq:ckm}
\end{equation}
Since $M_d$ does not mix the third generation, $|V_{cb}|$ and $|V_{ub}|$ are in fact the third components of the $c$ and $u$ eigenvectors of $M_u$, and the three invariants of $M_u$ fix $|a|$, $|b|$ and $|c|$ in terms of $m_u$, $m_c$ and $m_t$. These two quantities are therefore exact functions of the up-quark masses, independent of the down-type sector. The relation $|V_{cb}|\simeq\sqrt{m_c/m_t}$ was derived in Refs.~\cite{Harvey:1980je,Harvey:1981hk}, and $|V_{ub}/V_{cb}|\simeq\sqrt{m_u/m_c}$ holds whenever the $(1,1)$, $(1,3)$ and $(3,1)$ entries are sufficiently small and $|(1,2)|=|(2,1)|$~\cite{Hall:1993ni}. Both relations are predictions of the framework of Refs.~\cite{Dimopoulos:1992prl,Dimopoulos:1992prd} (see also Ref.~\cite{Naculich:1993ah}). Since the original texture describes the ten quark observables with seven real parameters and one phase, these are its two predictions. On the other hand, $|V_{us}|$ depends on $|A/A'|$ and on the phase, and is not predicted. For $|A|=|A'|$, it is determined up to the phase.

In the variant, $D$ and $D'$ give the $2$-$3$ and $1$-$3$ mixing angles of $U_{dL}$, $\sin\theta^d_{23}\simeq|CD'^*+DB^*|/m_b^2$ and $\sin\theta^d_{13}\simeq|AD'|/m_b^2$, so that $V_{cb}$ and $V_{ub}$ can be fitted~\cite{Roberts:2001zy}, while Eq.~\eqref{eq:massrel} still holds. Since $|A|/m_b\simeq5\times10^{-3}$, fitting $|V_{ub}|$ through $\theta^d_{13}$ requires $|D'|$ comparable to $m_b$. Indeed, the quark masses and the CKM matrix at $10^{16}$~GeV of Ref.~\cite{Antusch:2025hin}, including the CP phase, can be fitted within their uncertainties only for $0.4\lesssim|D'/B|\lesssim1.3$. This range is obtained at tree level, and it does not change when the regenerated zeros of Section~\ref{sec:loop} are included and the parameters are refitted. At these fit points, $m_\mu/m_s$ depends on $\kappa$ and is not fixed by the quark data. The fit points with $|\kappa|\lesssim0.4$ give $m_\mu/m_s\simeq2$--$5$. A sizable $(3,2)$ entry of the down-type mass matrix was used to correct $|V_{ub}/V_{cb}|$ in Ref.~\cite{Roberts:2001zy}. There, $|D'/B|\simeq0.2$--$0.3$ was sufficient for the data at that time, and larger values were allowed depending on the phases. A related texture with an asymmetry between the $(2,3)$ and $(3,2)$ entries of the down-type mass matrix is studied in Ref.~\cite{Belfatto:2023qza}. Since $M_e=M_d^T|_{C\to-3C}$, $|D'|\sim|B|$ implies a large left-handed $2$-$3$ rotation of the charged leptons, $\tan\theta^e_{23}\simeq|D'/B|$, namely, $22^\circ$--$52^\circ$ for the above range, which is the lopsided structure of Refs.~\cite{Albright:1998vf,Sato:1997hv}.

\subsection{Numerical comparison}\label{sec:numerical}
We take the $\overline{\rm MS}$ Yukawa couplings and CKM parameters of the SM at $10^{16}$~GeV from Ref.~\cite{Antusch:2025hin}, where they are obtained from the PDG 2024 quark masses and the UTfit 2023 CKM parameters with the two-loop RG equations. We evolve them further to $2\times10^{16}$~GeV with the one-loop SM RG equations. This short step changes the quantities in Table~\ref{tab:fit} by less than $1\%$, and including the two-loop terms in this step would change them by less than $0.1\%$.
In Sections~\ref{sec:size} and \ref{sec:ckm}, we use the values at $10^{16}$~GeV of Ref.~\cite{Antusch:2025hin} directly, without this last step. Since the Yukawa couplings change by about $1\%$ in this step, the fit range in Section~\ref{sec:ckm} does not change, and the numbers in Section~\ref{sec:size} change by at most about $3\%$ of their values.
Table~\ref{tab:fit} compares the values at $2\times10^{16}$~GeV with the leading-order predictions of the original GJ texture. For $|A|=|A'|$, with $C$ chosen to reproduce $m_s$ and $m_d$ and with $|V_{us}|$ fitted by the phase, the parameters are $|a/c|=1.45\times10^{-4}$, $|b/c|=0.0571$, $|A/B|=4.79\times10^{-3}$ and $|C/B|=0.0202$.

\begin{table}[h]
\centering
\begin{tabular}{ccc}
\toprule
quantity at $2\times10^{16}$~GeV & original GJ texture & SM running value\\
\midrule
$m_\tau/m_b$ & 1 & 1.60\\
$m_\mu/m_s$ & 3 & 4.43\\
$m_e/m_d$ & 1/3 & 0.42\\
$|V_{cb}|$ & $\sqrt{m_c/m_t}=0.057$ & 0.0475\\
$|V_{ub}|$ & $\sqrt{m_u/m_t}=0.0025$ & 0.0042\\
\bottomrule
\end{tabular}
\caption{Leading-order predictions of the original GJ texture compared with the SM running values of Ref.~\cite{Antusch:2025hin}. $|V_{us}|$ can be fitted by a phase. It ranges over $0.18$--$0.26$ in an explicit diagonalization with $|A|=|A'|$, against the observed value $0.225$.}
\label{tab:fit}
\end{table}

In the non-supersymmetric model, the observed mass ratios exceed the GJ values by 25--60\%, and the determinant relation in Eq.~\eqref{eq:massrel} is violated by a factor of about three. The predictions for $|V_{cb}|$ and $|V_{ub}|$ deviate by about 20\% and 40\%, respectively. These deviations are far beyond the uncertainties of the running values, which are at most about 2\%. They are known problems of the GJ texture and related symmetric textures~\cite{Roberts:2001zy,Belfatto:2023qza}.

In the minimal supersymmetric SM, $m_\tau/m_b$ at the GUT scale is reduced to about $1.3$ if the supersymmetric threshold corrections are neglected, while $m_\mu/m_s$ and $m_e/m_d$ remain close to the values in Table~\ref{tab:fit}~\cite{Antusch:2025hin}. The remaining deviations from the GJ values depend on the threshold corrections, which are enhanced for large $\tan\beta$. Improvements may also come from modified Clebsch--Gordan factors generated by higher-dimensional operators. Ratios such as $m_\tau/m_b=3/2$ and $m_\mu/m_s=9/2$ have been discussed in the supersymmetric case~\cite{Antusch:2009gu}. We have not performed a fit in such extended setups.

\section{Summary}\label{sec:summary}
In this paper, we have studied the GJ mass matrices in the $SU(5)$ GUT with the Higgs fields $\mathbf 5_H$ and $\mathbf{45}_H$ from the viewpoint of non-invertible selection rules. We have shown that the up-type GJ texture cannot be obtained from any Abelian symmetry with a single $\mathbf 5_H$, because the fusion of Abelian charges is unique, and that the non-invertible selection rules $\mathbb Z_M/H$, whose fusion yields sums of labels, realize the GJ textures exactly without additional Higgs fields. The smallest rules are $\mathbb Z_{31}/\langle5\rangle$ for the original texture and $\mathbb Z_{13}/\langle3\rangle$ for the variant with $(2,3)$ and $(3,2)$ entries in the down-type sector. These rules are the selection rules of the conjugacy classes of $\mathbb Z_M\rtimes H$, and the rules with a single sign flip, $H\simeq\mathbb Z_2$, do not realize the textures.

We have then studied the Higgs sector. The mixing of the doublets of $\mathbf 5_H$ and $\mathbf{45}_H$ can be obtained by assigning a label to $\mathbf{24}_H$. In the example based on $\mathbb Z_{30}/\langle11,-1\rangle$, the dimension-five Yukawa operators with one $\mathbf{24}_H$ are forbidden by the exact $\mathbb Z_2$ symmetry $\mathbf{24}_H\to-\mathbf{24}_H$, and $SU(5)$ is broken to the SM gauge group. On the other hand, the dimension-six operators with two $\mathbf{24}_H$ fill the texture zeros, and their coefficients must be smaller than about $0.04$.

We have estimated the radiative regeneration of the texture zeros and found that it changes the quark Yukawa eigenvalues by less than $2\%$ in the up-type sector and by less than $4\%$ in the down-type sector, and the CKM matrix elements by less than $5\%$ if the light Higgs doublet comes mostly from $\mathbf 5_H$. Therefore, the GJ textures are stable against the radiative violation of the selection rules. We have also compared the textures with the running values of the observed parameters at the GUT scale. Both textures imply $m_em_\mu m_\tau=m_dm_sm_b$ and $m_\tau\simeq m_b$, and the original texture fixes $|V_{cb}|$ and $|V_{ub}|$ in terms of the up-quark masses. In the non-supersymmetric model, the running values of $m_\tau/m_b$, $m_\mu/m_s$ and $m_e/m_d$ exceed the GJ values by 25--60\%, and the determinant relation is violated by a factor of about three. The predictions for $|V_{cb}|$ and $|V_{ub}|$ deviate from the running values by about 20\% and 40\%, respectively. A fit of the variant requires $0.4\lesssim|D'/B|\lesssim1.3$, which corresponds to a lopsided down-type mass matrix.

The remaining issues are the dimension-six operators with two $\mathbf{24}_H$, the domain walls associated with the $\mathbb Z_2$ symmetry, the agreement with the observed masses in the non-supersymmetric model, proton decay and gauge coupling unification, and the origin of the rules, for example, in string compactifications~\cite{Kobayashi:2024yqq,Kobayashi:2025ocp}. We also note that our scan has been restricted to $M\le40$ and to subgroups generated by at most two elements.

\section*{Acknowledgments}
This work is partially supported by Scientific Grants by the Ministry of Education, Culture, Sports, Science and Technology of Japan No.~23K03392 (N.H.).

\end{document}